\documentclass[11pt]{article}
\usepackage{fullpage}
\usepackage[T1]{fontenc}

\usepackage[utf8]{inputenc}
\usepackage{amsmath}
\usepackage{amsthm,amssymb}
\usepackage{nicefrac,amsfonts}
\usepackage{mathtools,leftindex,leftidx}
\usepackage{caption,subcaption}
\usepackage{algorithm}
\usepackage[noend]{algpseudocode}
\usepackage{epsfig,graphicx,graphics,color,tikz,tikz-cd,tcolorbox}
\usepackage{enumerate,enumitem}
\usepackage[sort,nocompress]{cite}
\usepackage{thm-restate}
\usepackage{xspace}
\usepackage{bbm}
\usepackage{hyperref}

\usepackage{mathrsfs}
\usepackage[capitalise,noabbrev]{cleveref}
\usepackage{float}
\usepackage{booktabs}
\usepackage{tabularx}
\usepackage{array}
\definecolor{tableheader}{RGB}{226,232,240}
\definecolor{tablerow}{RGB}{248,250,252}
\hypersetup{
    colorlinks=true,
    linkcolor=blue,
    citecolor=magenta,
    filecolor=magenta,
    urlcolor=cyan,
    linktoc=all
}
\usepackage{titling}

\algrenewcommand\algorithmicrequire{\textbf{Input:}}
\algrenewcommand\algorithmicensure{\textbf{Output:}}

\newlength{\bibitemsep}
\newlength{\bibparskip}
\let\oldthebibliography\thebibliography
\renewcommand\thebibliography[1]{%
  \oldthebibliography{#1}%
  \setlength{\parskip}{\bibitemsep}%
  \setlength{\itemsep}{\bibparskip}%
}

\makeatletter
\renewcommand{\paragraph}{%
  \@startsection{paragraph}{4}%
  {\z@}{1.6ex \@plus 1ex \@minus .2ex}{-0.5em}%
  {\normalfont\normalsize\bfseries}%
}
\makeatother

\allowdisplaybreaks[3]

\theoremstyle{plain}
\newtheorem{theorem}{Theorem}[section]

\newtheorem{lemma}[theorem]{Lemma}

\theoremstyle{definition}

\makeatletter
\AtBeginDocument{%

  \providecommand*{\theHALG@line}{}%
  \renewcommand*{\theHALG@line}{%
    \arabic{algorithm}.\arabic{ALG@line}}%
}
\makeatother

\let\oldchi\chi
\DeclareRobustCommand{\raisedchi}{{\mathpalette\irchi\relax}}
\newcommand{\irchi}[2]{\raisebox{\depth}{$#1\oldchi$}}
\let\chi\raisedchi

\newcommand{\cI}{\mathcal{I}}
\newcommand{\low}{\mathrm{low}}
\newcommand{\sm}{\setminus}
\newcommand{\cmax}{\chi_{\max}}
\newcommand{\outn}{\bot}

\hypersetup{
    pdftitle={A simple polynomial-time list coloring algorithm for intersection of matroids},
    pdfauthor={Kristóf Bérczi, Karthekeyan Chandrasekaran, Chandra Chekuri, Siyue Liu, R. Ravi}
}
\title{A simple polynomial-time list coloring algorithm\\for the intersection of matroids}
\thanksmarkseries{alph}
\newcommand{\authornewrow}{%
  \end{tabular}\par\medskip
  \begin{tabular}[t]{c}%
}

\author{
Kristóf Bérczi\thanks{%
\protect\hypertarget{elte}{}%
HUN-REN--ELTE Egerváry Research Group, Department of Operations Research, Eötvös Loránd University, and HUN-REN Alfréd Rényi Institute of Mathematics, Budapest, Hungary. Email: \texttt{kristof.berczi@ttk.elte.hu}. Supported by Lend\"ulet Programme LP2021-1/2021, by National Research, Development and Innovation Fund ADVANCED 150556, 153096, and by Dynasnet ERC Synergy project ERC-2018-SYG 810115.}
\and
Karthekeyan Chandrasekaran\thanks{%
\protect\hypertarget{illinois-affiliation}{}%
Grainger College of Engineering, University of Illinois, Urbana-Champaign, USA. Email: \texttt{\{karthe,chekuri\}@illinois.edu}. Supported in part by NSF grant CCF-2402667.}
\and
Chandra Chekuri\protect\hyperlink{illinois-affiliation}{\thanksmark{2}}
\authornewrow
Siyue Liu\thanks{%
\protect\hypertarget{cmu-affiliation}{}%
Carnegie Mellon University, Pittsburgh, USA. Email: \texttt{\{siyueliu,ravi\}@andrew.cmu.edu}. This material is based on research sponsored by the Air Force Office of Scientific Research under agreement number FA9550261B210. The U.S. Government is authorized to reproduce and distribute reprints for Governmental purposes notwithstanding any copyright notation thereon.}
\and
R. Ravi\protect\hyperlink{cmu-affiliation}{\thanksmark{3}}
}
\date{}

\begin{document}

\maketitle

\begin{abstract}
  Let $M_1,\dots,M_d$ be loopless matroids on the same ground set $E$, and let $\chi(M_i)$ be the least number of independent sets of $M_i$ that partition $E$. Very recently, Aharoni, Berger, Jo\'o, Kotlar and Ziv~\cite{ABJKZ} proved that $E$ can be colored by $1+\sum_{i=1}^d(\chi(M_i)-1)$ common independent sets. Arndt, Geelen and
  Swamy~\cite{AGS} obtained the same bound and a polynomial-time algorithm when all but one of the matroids are representable. These results
  improve previous nonconstructive~\cite{AB,ABGK,BG} and constructive~\cite{AMPSZ,BCCLR} bounds. We describe a simple polynomial-time algorithm that uses $1+\sum_{i=1}^d(\chi(M_i)-1)$ colors for arbitrary matroids that are given by independence oracles. The algorithm works for the list coloring version, even when colors arrive online and the lists are unknown in advance. 
\end{abstract}

\section{Introduction}
Let $M_1=(E,\cI_1),\dots,M_d=(E,\cI_d)$ be matroids on a common
finite set $E$.  We want to color the elements of $E$ with
as few colors as possible so that
each color class is a \emph{common independent set}, that is, a set
independent in every $M_i$, and let $\chi(M_1,\dots,M_d)$ denote the least
number of colors needed. We assume $E\ne\emptyset$ throughout, since otherwise
there is nothing to color. We also assume that the matroids have no loops,
since a loop cannot be colored. For a single matroid, $\chi(M)$ is the least number
of independent sets that partition $E$. It can be computed in
polynomial time by Edmonds' matroid partition
algorithm~\cite{Edmonds}. For $d\ge2$ the problem is hard. With two
matroids given by independence oracles, exponentially many oracle
calls are needed to find the optimum~\cite{BS}, and the problem is
NP-hard for matroids given explicitly~\cite{BS,BCK,HKK}. Clearly
$\chi(M_1,\dots,M_d)\ge\cmax$, where $\cmax=\max_i\chi(M_i)$.
A long line of work has examined upper bounds on $\chi(M_1,\dots,M_d)$ starting
with the work of Aharoni and Berger via topological methods~\cite{AB}.

We write $[m]=\{1,\dots,m\}$ and set
\begin{align*}
  k_i&=\chi(M_i)\quad \forall\ i\in[d],\text{ and }\\
  k&=1+\sum_{i=1}^d(k_i-1).
\end{align*}
We mention two very recent results that provide the state-of-the-art bounds.

\begin{theorem}[\cite{ABJKZ}]\label{t:abjkz}
$\chi(M_1,\dots,M_d) \le 1+\sum_{i=1}^d(\chi(M_i)-1)$.
\end{theorem}

The proof of the preceding theorem does not provide a polynomial-time algorithm for the coloring.
The next result gives a polynomial-time algorithm, but it needs an assumption on the matroids. Let $U_{a,b}$ be the uniform matroid of
rank $a$ on $b$ elements. A \emph{tensor product} of a matroid $M$ on
$E$ and a matroid $M'$ on $E'$, with rank functions $r$ and $r'$, is a
matroid on $E\times E'$ in which $X\times Y$ has rank $r(X) r'(Y)$
for all $X\subseteq E$ and $Y\subseteq E'$.

\begin{theorem}[\cite{AGS}]\label{t:ags}
Let $M_1,\dots,M_d$ be loopless matroids on the same ground set, and let $k=1+\sum_{i=1}^d(\chi(M_i)-1)$. Suppose that $M_i$ and $U_{\chi(M_i),k}$ have a tensor product $N_i$ for every $i=2,\dots,d$, while $M_1$ can be arbitrary. Then $\chi(M_1,\dots,M_d)\le k$. If polynomial-time independence oracles for $M_1$ and for $N_2,\dots,N_d$ are given, then a coloring with $k$ colors can be found in polynomial time. In particular, this is possible if $M_1$ is given by an independence oracle and $M_2,\dots,M_d$ are representable matroids given by their representations, possibly over different fields.
\end{theorem}

Not every pair of matroids
has a tensor product: Las Vergnas~\cite{las1981products} showed that, for example, the Vámos matroid and the rank-2 uniform matroid on three elements do not admit a tensor product. 

The purpose of this paper is to provide an efficient algorithmic version of the coloring theorem for all matroids. In fact, we prove the same
bound for list coloring, where each element has its own list of allowed
colors. For each color $j$, let $E_j\subseteq E$ be the set of elements
\emph{offered} color $j$, that is, those whose lists contain $j$ \footnote{In traditional list coloring we think of each element $e$ specifying a list $L_e$ of colors. We use a slightly different terminology due to the online version that we consider subsequently.}. 

\begin{theorem}\label{t:list}
Let $M_1,\dots,M_d$ be loopless matroids on a set $E$ of $n$ elements.
Suppose each $e\in E$ belongs to at least
\[
  k=1+\sum_{i=1}^d\bigl(\chi(M_i)-1\bigr)
\]
of the sets $E_j$. Then there is a partition $E=\bigsqcup_j S_j$
such that $S_j\subseteq E_j$ is a common independent set for every
color $j$. If the matroids are given
by independence oracles, such a coloring can be found in polynomial
time with $O(dn^3)$ oracle calls.
\end{theorem}

If all lists are equal to $[k]$, this is ordinary coloring. So we can
partition $E$ into at most $k$ common independent sets in polynomial time.
We obtain \Cref{t:list} from a game in which \emph{colors arrive
online}. The algorithm knows $E$ and the $d$ matroids upfront.
In each \emph{round} an adversary reveals a new color $j$ and the set $E_j$ of elements offered that color. 
If $S$ is the set of elements already
colored, the algorithm must immediately choose a common independent
set $S_j\subseteq E_j\sm S$ and give its elements color $j$. The
elements of $E_j\sm(S \cup S_j)$ are \emph{rejected} and remain
uncolored. The adversary sees all previous choices before specifying
the next offer. The algorithm has no information about future offers. 

This is the online list coloring game, also called the \emph{painting game}~\cite{Schauz,Zhu}, which differs from the other online coloring model where elements arrive online and the algorithm assigns a color to each element at its arrival.
Our guarantee applies to the painting game.

\begin{theorem}\label{t:main}
  Let $M_1,\dots,M_d$ be loopless matroids on a set $E$ of $n$
  elements. When colors arrive online, there is a deterministic algorithm
  that colors every element by the time it has been offered
  $k=1+\sum_{i=1}^d(\chi(M_i)-1)$ colors. If the matroids are given by
  independence oracles, the algorithm makes $O(dn^3)$ oracle calls in
  total, and its running time is polynomial.
\end{theorem}

To deduce \Cref{t:list}, process the colors appearing on the lists in
any order. When color $j$ is processed, present $E_j$ to the algorithm.
Each element $e$ belongs to at least $k$ sets $E_j$, so \Cref{t:main}
guarantees that it receives a color from its list. 


\paragraph{Other related work.} \Cref{tab} lists the bounds that are
closest to our result. The first ones were proved by topological
methods, which do not give efficient algorithms. Aharoni and
Berger~\cite{AB} showed that two matroids need at most $2\cmax$
colors, and Berger and Guo~\cite{BG} improved this to
$\chi(M_1)+\chi(M_2)$.  For $d$ matroids, Aharoni, Berger, Guo and
Kotlar~\cite{ABGK} proved the bound $(2d-1)\cmax$.

\begin{table}[ht]
\centering\small
\begin{tabular}{@{}llccl@{}}
\toprule
matroids & number of colors & polynomial time & lists & reference\\
\midrule
two & $\chi(M_1)+\chi(M_2)$ & -- & yes & \cite{BG}\\
$d$ & $(2d-1)\cmax$ & -- & yes & \cite{ABGK}\\
one, and $d-1$ partition matroids & $1+\sum_i(\chi(M_i)-1)$ & yes & yes & \cite{AMPZ}\\
$d$ & $d(d-1)\cmax$ & yes & -- & \cite{AMPSZ}\\
$d$ & $(2d-1)\cmax-(2d-2)$ & -- & -- & \cite{BCCLR}\\
$d$ & $(4d-2)\cmax$ & yes & -- & \cite{BCCLR}\\
$d$ & $1+\sum_i(\chi(M_i)-1)$ & -- & -- & \cite{ABJKZ}\\
one, and $d-1$ representable matroids & $1+\sum_i(\chi(M_i)-1)$ & yes & -- & \cite{AGS}\\
$d$ & $1+\sum_i(\chi(M_i)-1)$ & yes & yes & this paper\\
\bottomrule
\end{tabular}
\caption{Bounds for coloring matroid intersections. The matroids are arbitrary unless stated
otherwise, and $d\ge2$. A dash means that the paper does not state such a result. Representable matroids are
given by their representations.}\label{tab}
\end{table}

Algorithms for general matroids are more recent.
Arndt, Moseley, Pruhs
and Zlatin~\cite{AMPZ} gave a polynomial-time algorithm that uses
$1+\sum_i(\chi(M_i)-1)$ colors when all matroids but one are partition
matroids; their algorithm also handles the list coloring version.  
For $d$ arbitrary matroids, Arndt, Moseley, Pruhs, Swamy and
Zlatin~\cite{AMPSZ} obtained $d(d-1)\cmax$ colors in polynomial time. For two matroids, they also give a randomized algorithm that
uses $(1+\varepsilon)\cmax$ colors when $\cmax$ is $\Omega(\log n/\varepsilon^5)$. B\'erczi, Chandrasekaran, Chekuri, Liu and
Ravi~\cite{BCCLR} obtained $(4d-2)\cmax$ colors for $d$ matroids in
polynomial time, as a special case of a result on polymatroids.

As we already mentioned, two very recent papers are closest to
ours. Aharoni, Berger, Jo\'o, Kotlar and Ziv~\cite{ABJKZ} proved that
$1+\sum_i(\chi(M_i)-1)$ colors suffice for all matroids. They first
enlarge the ground set, and then choose for each matroid a partition
into bases so that these partitions together are optimal in a certain
lexicographic order. The proof does not give an efficient
algorithm. Arndt, Geelen and Swamy~\cite{AGS} gave a polynomial-time
algorithm with the same number of colors when all matroids, except
possibly one, have tensor products with certain uniform matroids, and
these products can be computed efficiently. This includes all
representable matroids that are given by a
representation. \Cref{t:list} gives this number of colors in
polynomial time for all matroids, and it also gives the list coloring
version, which is not considered in these two papers.

\paragraph{List coloring.} For a single matroid $M$,
Seymour~\cite{Seymour} proved that lists of size $\chi(M)$
suffice. For the matchings of a bipartite graph, Galvin~\cite{Galvin}
proved that the list size that is needed is equal to the number of
colors that is needed. 
Garami~\cite{Garami} recently showed that this is not
true for all pairs of matroids. In the example given there,
$\chi(M_1,M_2)=2$, but lists of size $3$ are needed. B\'erczi,
Schwarcz and Yamaguchi~\cite{BSY} gave bounds for two matroids from
several standard classes. For arbitrary matroids, the known bounds on
the list size were $\chi(M_1)+\chi(M_2)$ for two matroids~\cite{BG},
and $(2d-1)\cmax$ and $d\chi(M_1,\dots,M_d)$ for $d$
matroids~\cite{ABGK}. Their proofs are
topological. \Cref{t:list} improves all three bounds for
$d\ge2$, because $k\le d \cmax-(d-1)$ and
$\cmax\le\chi(M_1,\dots,M_d)$. For graphs, the list coloring game
in which colors arrive online was introduced by Schauz~\cite{Schauz}
and Zhu~\cite{Zhu}. For a single
matroid, \Cref{t:main} was proved by Laso\'n and
Lubawski~\cite{LL}. Their algorithm also maintains a partition into
$\chi(M)$ independent sets, but it is different from ours. Their algorithm removes the colored
elements from the partition, and it needs all elements that it selects to
be colored; this approach does not extend to more than one matroid.

\subsection{Technical idea}
We first recall the greedy algorithm for coloring the edges of a
bipartite graph when colors arrive online. Let $\Delta_1$ be the maximum
degree on the left side, and let $\Delta_2$ be the maximum degree on
the right side. Let $M_1$ be the partition matroid in which a set of edges is
independent if it has at most one edge at each left vertex, and define
$M_2$ in the same way for the right vertices. The common independent
sets are the matchings, and $\chi(M_1)=\Delta_1$ and
$\chi(M_2)=\Delta_2$. When color $j$ arrives, the greedy algorithm
gives it to a \emph{maximal} matching in $E_j\sm S$, where $S$ is the set of already colored edges. If an edge
$e\in E_j\sm S$ is rejected, then an edge
that shares an endpoint with $e$ received the color. At most
$(\Delta_1-1)+(\Delta_2-1)$ edges share an endpoint with $e$, and each
of them is colored only once. So $e$ is colored by the time it has
been offered $1+(\Delta_1-1)+(\Delta_2-1)$ colors, which is exactly
the bound in \Cref{t:main}.

For general matroids it is not enough to take an arbitrary maximal common
independent set in each round, even when $d=1$. For example, let $E$ be the set
of edges of $K_4$, and let the independent sets be the forests. Then $E$ can be
partitioned into two spanning trees. But if the first color goes to the three
edges incident to a vertex, then the other three edges form a triangle and need two
more colors. We need a more careful choice. We also need a different way to
count rejections, because there need not be a single colored element that is
responsible for a rejection.

To find both, we look at bipartite graphs in a slightly different
way. If a vertex $v$ has $\deg(v)$ edges incident to it, we give it $\deg(v)$ slots, numbered
$1,\dots,\deg(v)$. When an edge incident to $v$ is colored, it takes the lowest free slot of $v$. If an edge $e$ incident to $v$ is rejected because another edge at $v$ received the color, then the lowest slot of $v$ that is still free
for $e$ goes up by at least one. This happens at most $\deg(v)-1$ times. Note that the edges in slot~$t$
of all left vertices together form an independent set of $M_1$. 

For a general matroid $M_i$, we replace the slots by $k_i$ numbered
\emph{bins}. When we color an element, we \emph{pin} it to one bin in
each matroid. The pin stays in place for the rest of the algorithm.
The pinned elements in the bins of $M_i$ form a \emph{configuration}.
We maintain the following invariant in each matroid. We can distribute
all the uncolored elements among the bins so that each bin is
independent and all pins stay in place. We call such a configuration
\emph{extendable} and the resulting partition of $E$ a \emph{proper
extension}.

An uncolored element $e$ is \emph{addable} to a bin if some proper
extension puts $e$ in that bin. Let $\low_i(e)$ be the index of the
lowest bin to which $e$ is addable in $M_i$. Initially $\low_i(e)=1$,
since we can renumber the bins freely. Each pin restricts the choice
of proper extensions, so $\low_i(e)$ can only increase. The invariant
ensures that it never exceeds $k_i$.

The key observation is that in any one proper extension, the
uncolored elements that occupy their lowest possible bins form an
independent set in $M_i$ (\Cref{lem:independence}). This holds
even when those elements lie in different bins. In a bipartite graph,
all uncolored edges at a vertex have the same lowest free slot, and
only one of them can occupy it. For general matroids we prove the
observation by exchanging elements along a directed cycle.

This suggests a greedy rule. When color $j$ arrives, each (as yet uncolored)
$e\in E_j\sm S$ requests bin $\low_i(e)$ in each $M_i$,
using the values at the start of the round. We consider these elements
in any order. If $e$ is still addable to every bin it requested, we
give it color $j$ and pin it to those bins. Otherwise we reject it.
We test addability separately in each matroid, taking into account the
pins placed earlier in the round. Thus $S_j$ is a maximal subset of
$E_j\sm S$ whose requests can be met simultaneously in
each matroid. The key observation shows that $S_j$ is a common
independent set. Note that $S_j$ is nonempty since the first uncolored element we test will pass in all matroids.

Each rejection means that $\low_i(e)$ has increased in at least one
matroid since the start of the round. Hence $e$ can be rejected at most
$\sum_i(k_i-1)$ times. In the example of $K_4$, all edges ask for
bin~1 in the first round. Once two edges at a vertex are pinned there,
the third edge at this vertex is rejected, because otherwise the
remaining triangle would have to be in bin~2.

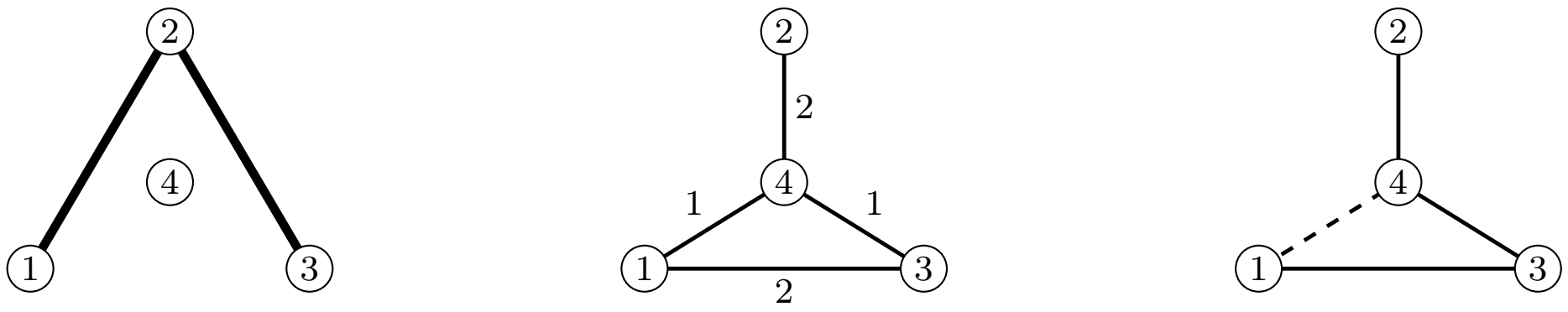
\begin{figure}[ht]
\centering
\begin{tikzpicture}[scale=1.1,
  v/.style={circle,draw,fill=white,inner sep=1.3pt,font=\scriptsize},
  pinned/.style={line width=2pt}, edge/.style={line width=0.9pt},
  rejected/.style={line width=0.9pt,dashed},
  low/.style={midway,inner sep=2pt,font=\scriptsize}]
\newcommand{\pts}{\coordinate (a) at (0,0); \coordinate (b) at (1,1.7);
  \coordinate (c) at (2,0); \coordinate (d) at (1,0.62);}
\newcommand{\verts}{\node[v] at (a) {1}; \node[v] at (b) {2}; \node[v] at (c) {3}; \node[v] at (d) {4};}
\begin{scope}
  \pts \draw[pinned] (a)--(b)--(c); \verts
  \node[font=\small] at (1,-0.65) {(a) pinned to bin~1};
\end{scope}
\begin{scope}[xshift=4.4cm]
  \pts \draw[edge] (a)-- node[low,below] {2} (c); \draw[edge] (b)-- node[low,right] {2} (d);
  \draw[edge] (a)-- node[low,above left] {1} (d); \draw[edge] (c)-- node[low,above right] {1} (d); \verts
  \node[font=\small] at (1,-0.65) {(b) values $\low(e)$};
\end{scope}
\begin{scope}[xshift=8.8cm]
  \pts \draw[edge] (a)--(c)--(d)--(b); \draw[rejected] (a)--(d); \verts
  \node[font=\small] at (1,-0.65) {(c) second round};
\end{scope}
\end{tikzpicture}
\caption{The example on $K_4$ with $E_1=\{12,23\}$ and $E_2=\{13,14,24,34\}$.
(a)~After the first round, the edges of $S_1=\{12,23\}$ are pinned to bin~1.
(b)~The value $\low(e)$ of each uncolored edge $e$ at the start of the second
round. (c)~The second round when $14$ is considered last. The solid edges form
$S_2=\{13,24,34\}$, and the dashed edge $14$ is rejected since its low bin~1 already contains $12, 23, 34$ when it is considered.}\label{fig:k4}
\end{figure}

\paragraph{Example.} We return to $K_4$, but now suppose that
$E_1=\{12,23\}$. Both edges received the first color and are pinned to
bin~1. There is only one matroid, so we write $\low$ for $\low_1$. Edge $13$
forms a triangle with the two pinned edges, so $\low(13)=2$. Edge $24$ also has
$\low(24)=2$, for a less direct reason. The edges $13,14,34$ form a triangle,
so they cannot all be in bin~2. Since $13$ must be there, one of $14,34$ is in
bin~1. That bin then has three edges, so there is no room in it for $24$. On
the other hand, $\low(14)=\low(34)=1$. See \Cref{fig:k4}(a) and~(b).

Now suppose that $E_2=\{13,14,24,34\}$ and that $14$ is considered last; see
\Cref{fig:k4}(c). Each edge $e$ requests bin $\low(e)$. The edges $13$ and
$24$ are pinned to bin~2, and $34$ is pinned to bin~1. The configuration is
now $I_1=\{12,23,34\}$ and $I_2=\{13,24\}$. Edge $14$ also requested bin~1,
but it is no longer addable to it, since $I_1\cup\{14\}$ contains a cycle. So
$14$ is rejected, and $S_2=\{13,24,34\}$. These edges were pinned to different
bins, but together they form a tree, as guaranteed by \Cref{lem:independence}.

\section{The algorithm and its analysis}\label{s:alg}
We start with the notion of configurations and extendable configurations to formally describe the algorithm.

Let $M=(E,\cI)$ be a matroid, $S\subseteq E$ be a subset, and $m$ be a positive integer. A \emph{configuration}
of $S$ is a partition of $S$ into $m$ ordered \emph{bins}, $I_1,\ldots, I_m$, denoted by $S=I_1\sqcup\cdots\sqcup I_m$ such that $I_t$ is an independent set in $M$ for all $t\in [m]$. 
We call $S=I_1\sqcup\cdots\sqcup I_m$ an \emph{extendable configuration} if
there exists a partition of $E$ into $m$ bins $J_1,\dots,J_m$ that
extends the given binning of $S$ and in which the elements of each
bin form an independent set in $M$. Here, extending the binning
means that for each $t\in[m]$, $J_t$ contains every element of $I_t$.
We call such a partition a \emph{proper extension} of the configuration. 

Given a configuration $S=I_1\sqcup\cdots\sqcup I_m$,
an element $e\in E\sm S$ is \emph{addable} to bin $t$ if replacing $I_t$ by $I_t\cup\{e\}$ gives an extendable configuration of $S\cup\{e\}$. Equivalently, some proper extension has $e\in J_t$. Thus, in an
extendable configuration, every $e\in E\sm S$ is addable to at least
one bin. A key definition is the following. For $e\in E\sm S$,
let $\low(e)\coloneqq\min\{t\in[m]:e\text{ is addable to }I_t\}$. Technically the definition is with respect to a given set $S \subseteq E$ and a configuration of $S$ but we will avoid specifying the configuration explicitly to keep the notation simple. When $S= \emptyset$, we have a trivial configuration and $\low(e) = 1$ for each element $e$. 

The key technical lemma about the $\low$ values that we will exploit is the following.

\begin{lemma}\label{lem:independence}
Given a matroid $M=(E,\cI)$ and a subset $S\subseteq E$, let
$S=I_1\sqcup\cdots\sqcup I_m$ be an extendable configuration and let 
$E=J_1\sqcup\cdots\sqcup J_m$ be any fixed proper extension of this configuration. For $e\in E\sm S$,
let $\low(e)$ be with respect to the configuration $S=I_1\sqcup\cdots\sqcup I_m$.
Then $T\coloneqq\{e\in E\sm S:e\in J_{\low(e)}\}$ is an independent set.
\end{lemma}

We postpone the proof of the preceding lemma to Subsection~\ref{subsec:lemmaproof} and describe the algorithm and its correctness assuming the lemma.

\subsection{The algorithm}\label{s:rounds}

For each $M_i$, the algorithm maintains an extendable configuration
$S=I^i_1\sqcup\cdots\sqcup I^i_{k_i}$ of the colored elements $S$, where
$k_i=\chi(M_i)$. When it colors an element, it \emph{pins} the element to one bin in each matroid for the rest of the algorithm. The bins serve only to
decide which elements receive a color. Elements of the same color may
lie in different bins, and an element may be in bin~1 for one matroid
and in bin~3 for another. For $e\in E\sm S$, write $\low_i(e)$ for the value of $\low(e)$ with respect to the configuration  $S=I^i_1\sqcup\cdots\sqcup I^i_{k_i}$. 
Before the first color arrives, set $S=\emptyset$ and
$I^i_t=\emptyset$ for every $i\in[d]$ and $t\in[k_i]$.
Initially $\low_i(e)=1$ for every $e$ and $i$. Adding pins can only restrict the set of proper extensions, so $\low_i(e)$ never decreases while $e$ remains uncolored.

It remains to specify the online algorithm. This is described formally in \Cref{alg:greedy} which is one round for each arriving color $j$ and the subset of elements $E_j\subseteq E$ offered color $j$. The algorithm retains $S$ and its configurations for each matroid $i$ between rounds.
The algorithm chooses a \emph{maximal} subset of $E_j \setminus S$ to color according to the following criteria. 
For each $e \in E_j \setminus S$ the algorithm computes
$\low_i(e)$ values and stores them as $\low_i(e)$ to indicate that the values are not changed during the round.
The algorithm considers elements of $E_j \setminus S$ one by one. When considering an element $e$, it is colored $j$ if it can be added, in each $M_i$, to the bin $\low_i(e)$; we test addability in the \emph{current} configuration of $S\cup S_j$, including all pins placed earlier in the round. For example, two
parallel elements $e,f$ in $M_i$ may both be addable to bin 1. Once we pin
$e$ there, the lowest possible bin for $f$ has index at least~2 which is larger than $\low_i(f) = 1$ so it is rejected.

\begin{algorithm}[bhtp]
\caption{Online coloring in one round}\label{alg:greedy}
\begin{algorithmic}[1]
\Require The new color $j$ and the set $E_j$ of elements offered color $j$, and the current configurations $S=I^i_1\sqcup\cdots\sqcup I^i_{k_i}$ for every $i\in[d]$. 
\Ensure The set $S_j\subseteq E_j$ of elements receiving color $j$.
\For{every $e\in E_j\sm S$ and every $i\in[d]$}
\State 
  $\low_i(e)\gets\min\{ t\in[k_i]: e\text{ is addable to }I^i_t\text{ in }M_i\}$
\EndFor
\State $S_j\gets\emptyset$
\For{each $e\in E_j\sm S$, in any order}
  \If{$e$ is addable to $I^i_{\low_i(e)}$ in $M_i$ for every $i\in[d]$}
    \State $S_j\gets S_j\cup\{e\}$
    \State $I^i_{\low_i(e)}\gets I^i_{\low_i(e)}\cup\{e\}$ for every $i\in[d]$
  \EndIf
\EndFor
\State $S\gets S\cup S_j$
\State \Return $S_j$
\end{algorithmic}
\end{algorithm}

The correctness is established via three simple lemmas. The first lemma is easy to see since the algorithm 
starts with an empty configuration which is extendable by choice of $k_i$, and then it explicitly ensures it by its choice of adding elements to $S_j$.
\begin{lemma}
For each matroid $M_i$, pinning each element $e$ of $S_j$ to bin $\low_i(e)$ ensures extendability of the configuration. 
\end{lemma}

Note that the first element considered in a nonempty round is always accepted. The second lemma shows that the set of colored elements in each round is a common independent set.
\begin{lemma}\label{c:low}
For every color $j$, the color class $S_j\subseteq E_j$ is independent in every $M_i$.
\end{lemma}

\begin{proof}
Fix $i$ and $j$, and let $S$ and $\low_i(e)$ refer to the start of
the round for color $j$. Any proper extension
$E=J^i_1\sqcup\cdots\sqcup J^i_{k_i}$ at the end of the round extends
the configuration at its start and has $e\in J^i_{\low_i(e)}$ for every
$e\in S_j\subseteq E_j\sm S$. By \Cref{lem:independence} and the
downward-closedness of $\cI_i$, we have $S_j\in\cI_i$.
\end{proof}

\begin{lemma}\label{lem:offers}
Every element $e$ receives a color by its $k$th offer, where
$k=1+\sum_{i=1}^d(k_i-1)$.
\end{lemma}

\begin{proof}
If $e\in E_j\sm S$ is rejected, it is no longer addable to its
requested bin in some $M_i$. No lower bin was available at the start
of the round, so $\low_i(e)$ has increased by at least one. Since
$\low_i(e)$ starts at $1$, never decreases, and never exceeds $k_i$,
the total number of rejections of $e$ is at most
$\sum_{i=1}^d(k_i-1)=k-1$. Therefore, $e$ cannot be rejected on its $k$th offer.
\end{proof}

\subsection{Proof of Lemma~\ref{lem:independence}}
\label{subsec:lemmaproof}

Write $I+y=I\cup\{y\}$ and
$I-x=I\sm\{x\}$. For an independent set $I$ of a matroid $M=(E,\cI)$,
the \emph{exchangeability graph} $G(I)$ is the bipartite graph with
parts $I$ and $E\sm I$. An element $x\in I$ is adjacent to
$y\in E\sm I$ if $I-x+y\in\cI$. We need the following lemma of
Krogdahl~\cite{Krogdahl1977}. 

\begin{lemma}\label{lem:unique-pm}
Let $M=(E,\cI)$ be a matroid and $I\in\cI$. Let $X\subseteq I$ and $Y\subseteq E\sm I$ satisfy
$|X|=|Y|$. If the subgraph of $G(I)$ induced by $X\cup Y$ has a
unique perfect matching, then $(I\sm X)\cup Y$ is independent.
\end{lemma}

Recall that a set \emph{spans} an element if adding the
element does not increase the rank of the set.

\begin{proof}[Proof of Lemma~\ref{lem:independence}]
Assume for the sake of contradiction that $T\notin \cI$. Then there exists a
circuit $C\subseteq T$.

Build a directed graph $D$ on the vertex set $C$ as follows. For every $x\in
C\cap J_t$ and $y\in C\sm J_t$, add an arc $(y,x)$ if $J_t-x+y\in \cI$.
First, we claim that $D$ has a directed cycle. Observe that every node $x\in
C$ has at least one incoming arc, since otherwise $J_t-x$ spans $C-x$, which
implies that $J_t-x$ spans $x$ since $C-x$ spans $x$, contradicting the
independence of $J_t$. Therefore, $D$ has a directed cycle. We pick a shortest
directed cycle $R$ with vertices $V(R)$.

Let $E=J'_1\sqcup\cdots\sqcup J'_m$ be the partition obtained by
simultaneously exchanging elements along the cycle $R$, that is, for every arc
$(y,x)\in R$, we move $y$ to the bin containing $x$. We claim that
$E=J'_1\sqcup\cdots\sqcup J'_m$ is another proper extension of
$S=I_1\sqcup\cdots\sqcup I_m$. Indeed, the partition $E=J'_1\sqcup\cdots\sqcup
J'_m$ extends $S=I_1\sqcup\cdots\sqcup I_m$ because only elements in
$V(R)\subseteq C\subseteq T\subseteq E\sm S$ are swapped. To see that it is a
proper extension, it suffices to prove that $J'_t\in\cI$ for every $t\in[m]$.
Suppose that $J'_t\notin\cI$ for some $t\in[m]$. Let $X\coloneqq V(R)\cap J_t$
and $Y\coloneqq\{y:(y,x)\in R\text{ for some }x\in X\}$. Then $J'_t=(J_t\sm
X)\cup Y$, and the arcs $\{(y,x)\in R:x\in J_t\}$ form a perfect matching
between $X$ and $Y$ in the exchangeability graph $G(J_t)$. By
\Cref{lem:unique-pm}, this perfect matching cannot be unique. This implies
that there exists an arc $(y,x)$ of $D$ not in $R$ for some $y\in Y$ and $x\in
X$. This arc together with the path from $x$ to $y$ along $R$ gives a shorter
directed cycle, a contradiction to the minimality of $R$.

For $e\in V(R)\subseteq C\subseteq T$, we have that $e\in J_{\low(e)}$ by the
definition of $T$. Since $E=J'_1\sqcup\cdots\sqcup J'_m$ is a proper
extension, for every $(y,x)\in R$ where $x\in J_{\low(x)}$, $y$ is addable to
$I_{\low(x)}$ by definition. By the minimality of $\low(y)$, we have that $\low(y)\le
\low(x)$. Since $x$ and $y$ belong to different bins in the original proper
extension, $\low(x)>\low(y)$. Therefore, for $e\in V(R)$, the index $\low(e)$ strictly
increases along the directed cycle $R$, which is not possible. This gives a
contradiction to the assumption that $T\notin \cI$.
\end{proof}

\subsection{Polynomial time implementation via matroid union}\label{s:partition}

Let $N_1,\dots,N_m$ be matroids on $F$. Their \emph{union}
$N_1\vee\cdots\vee N_m$ is the matroid on $F$ in which $A\subseteq F$
is independent if and only if $A$ admits a partition
$A=A_1\sqcup\cdots\sqcup A_m$ with $A_s$ independent in $N_s$ for
each $s\in[m]$. Given independence oracles for the $N_s$, Edmonds'
matroid union algorithm~\cite{Edmonds,EF} tests independence in
their union in polynomial time.

We use this algorithm to implement \Cref{alg:greedy} in polynomial
time. To compute $k_i$, we try $m=1,\dots,n$ until $E$ is independent
in the union of $m$ copies of $M_i$.

To test whether $e$ is addable to $I^i_t$, we temporarily replace
$I^i_t$ by $I^i_t\cup\{e\}$, keeping all pins placed earlier in the
round. If the enlarged bin is dependent, the test fails. Otherwise,
let $F\coloneqq E\sm\bigcup_{s=1}^{k_i}I^i_s$ be the set of remaining
unpinned elements. For each $s\in[k_i]$, contract $I^i_s$ in $M_i$
and restrict to $F$ to obtain $N_s$. Each independence test in $N_s$
takes one oracle call to $M_i$, since $A\subseteq F$ is independent
in $N_s$ if and only if $I^i_s\cup A$ is independent in $M_i$.
By the definition of matroid union, the resulting configuration has
a proper extension if and only if $F$ is independent in
$N_1\vee\cdots\vee N_{k_i}$.

For each $e\in E_j\sm S$, we test at most $k_i$ bins to find $\low_i(e)$ and retest
the requested bin once. This gives at most $n(k_i+1)$ tests per
matroid per round. Each nonempty round colors at least one element,
so there are at most $n$ such rounds. Together with
\Cref{c:low,lem:offers}, this proves \Cref{t:main} except for the
oracle bound, which we establish in \Cref{s:time}.

\section{Fewer oracle calls}\label{s:time}

In \Cref{s:partition}, we solve a matroid union problem for each
addability test. We now show that, given a proper extension, we can
answer all addability questions for the current configuration with
$O(n^2)$ oracle calls per matroid. Since the configuration changes
only when we pin an element, this gives the bound in \Cref{t:main}.

Let $M=(E,\cI)$ be a matroid, $S=I_1\sqcup\cdots\sqcup I_m$ a
configuration and $e\in E\sm S$. Suppose that
$E\sm\{e\}=J_1\sqcup\cdots\sqcup J_m$, where $I_t\subseteq J_t$
and $J_t\in\cI$ for every $t\in[m]$. Given $A\subseteq[m]$, we
would like to decide whether there is a proper extension in which
$e$ belongs to some bin $t\in A$. We will use $A=[m]$ to compute
the first proper extension and $A=\{t\}$ to test whether $e$ is
addable to $I_t$.

Let $U\coloneqq E\sm S$. Build a directed graph $D$ on the vertex
set $U\cup\{\outn\}$ as follows. For every $t\in[m]$ and
$u\in U\sm J_t$, add an arc $(u,\outn)$ with label $t$ if
$J_t+u\in\cI$. Otherwise, for every $v\in J_t\cap U$, add an arc
$(u,v)$ with label $t$ if $J_t-v+u\in\cI$. Observe that these $v$
are precisely the unpinned elements of $J_t$ in the unique circuit
of $J_t+u$. Of the arcs leaving $e$, keep only those with labels in
$A$.

\begin{lemma}\label{lem:path}
There is a proper extension of $S=I_1\sqcup\cdots\sqcup I_m$ with
$e$ in a bin $t\in A$ if and only if $\outn$ is reachable from $e$
in $D$.
\end{lemma}

\begin{proof}
Suppose first that $\outn$ is reachable from $e$ in $D$. Let
$P=(u_0,u_1,\dots,u_p,\outn)$ be a shortest directed path from
$u_0=e$ to $\outn$, and let $t_s$ be the label of the arc of $P$
leaving $u_s$. Let $E=J'_1\sqcup\cdots\sqcup J'_m$ be the partition
obtained by simultaneously moving $u_s$ to bin $t_s$ for
$s=0,\dots,p$. We claim that this is a proper extension with $e$ in
bin $t_0\in A$. Indeed, only elements in $U$ are moved, so it
suffices to prove that $J'_t\in\cI$ for every $t\in[m]$.

Suppose for the sake of contradiction that $J'_t\notin\cI$ for some
$t\in[m]$. Let $B=J_t+u_p$ if $t=t_p$ and $B=J_t$ otherwise.
Observe that $B\in\cI$ by the definition of the arc $(u_p,\outn)$.
Let $X_t\coloneqq\{u_{s+1}:0\le s<p,\ t_s=t\}$ and
$Y_t\coloneqq\{u_s:0\le s<p,\ t_s=t\}$. Then $J'_t=(B\sm X_t)\cup Y_t$.
For every $u_s\in Y_t$, the unique circuit of $J_t+u_s$ contains
$u_{s+1}$ and is also the unique circuit of $B+u_s$. Thus the arcs
$(u_s,u_{s+1})$ with $u_s\in Y_t$ form a perfect matching between
$X_t$ and $Y_t$ in the exchangeability graph $G(B)$. By
\Cref{lem:unique-pm}, this perfect matching cannot be unique. Consider
another perfect matching and let $s$ be the smallest index for which
$u_s$ is matched to some $u_{h+1}\ne u_{s+1}$. By the minimality
of $s$, we have $h>s$. It follows that $u_{h+1}$ belongs to the
unique circuit of $J_t+u_s$, so $(u_s,u_{h+1})$ is an arc of $D$.
This contradicts the minimality of $P$.

Conversely, suppose that $\outn$ is not reachable from $e$ in $D$.
Let $Y$ be the set of elements of $U\sm\{e\}$ reachable from $e$.
We claim that $I_t\cup(J_t\cap Y)$ spans $Y$ for every $t\in[m]$.
Indeed, for every $y\in Y\sm J_t$, we have $J_t+y\notin\cI$ since
otherwise $(y,\outn)$ would be an arc of $D$. Every unpinned element
of $J_t$ in the unique circuit of $J_t+y$ is reachable from $y$ and
hence belongs to $Y$. Thus $I_t\cup(J_t\cap Y)$ spans $y$. The same
argument applied to the arcs leaving $e$ shows that
$I_t\cup(J_t\cap Y)$ also spans $e$ for every $t\in A$.

Suppose for the sake of contradiction that $E=J'_1\sqcup\cdots\sqcup
J'_m$ is a proper extension with $e\in J'_a$ for some $a\in A$.
For every $t\in[m]$, the set $I_t\cup(J'_t\cap Y)$ is independent
and is spanned by $I_t\cup(J_t\cap Y)$. Since $I_t\cap Y=\emptyset$,
we have $|J'_t\cap Y|\le |J_t\cap Y|$. For $t=a$, we can also
include $e$ in the independent set, so $|J'_a\cap Y|+1\le |J_a\cap Y|$.
Summing over all $t\in[m]$ gives $|Y|+1\le |Y|$, a contradiction.
\end{proof}

\begin{proof}[Proof of \Cref{t:main}]
Fix $i\in[d]$.
To compute $k_i$, we start with no bins and consider the elements of
$E$ one at a time. We maintain a partition of the elements considered
so far into a minimum number of independent sets of $M_i$. Suppose
we have $m$ bins and the next element is $e$. Apply \Cref{lem:path}
to the restriction of $M_i$ to these elements together with $e$, with
no pins and $A=[m]$. If $\outn$ is reachable, we insert $e$ along a
shortest path. Otherwise, no partition into $m$ independent sets
exists. Indeed, for the set $Y$ in the proof of \Cref{lem:path}, each
$J_t\cap Y$ is a basis of $Y\cup\{e\}$, so
$|Y\cup\{e\}|=m r_i(Y\cup\{e\})+1$, where $r_i$ is the rank
function of $M_i$. We then open a new bin containing only $e$, since
$M_i$ is loopless. This gives a proper extension of the empty
configuration with $k_i$ bins.

During \Cref{alg:greedy}, we maintain a proper extension
$E=J_1\sqcup\cdots\sqcup J_{k_i}$ in $M_i$ and the graph $D$ defined
above for these bins with all labels allowed. In round $j$, the set
of unpinned elements is $U=E\sm(S\cup S_j)$. Let $e\in J_b\cap U$.
We claim that we can test whether $e$ is addable to $I_a$ without
further oracle calls. If $a=b$, the current proper extension suffices.
Otherwise, by \Cref{lem:path}, it suffices to test whether $\outn$ is
reachable from $e$ after removing $e$ from $J_b$ and taking $A=\{a\}$.

In a copy of $D$, delete every arc leaving $e$ whose label differs from $a$.
For every arc $(u,e)$ of $D$, replace all arcs with label $b$ leaving
$u$ by the single arc $(u,\outn)$ with label $b$. To see that these
changes suffice, let $u\in U\sm J_b$. If $J_b+u$ is independent,
then so is $J_b-e+u$. Otherwise, the unique circuit of $J_b+u$
contains $e$ if and only if $(u,e)$ is an arc of $D$. In this case
$J_b-e+u$ is independent. If the circuit avoids $e$, it is unchanged.

Thus we can compute $\low_i(e)$ for each $e\in E_j\sm S$ at the start
of the round and test the requests during the round by graph searches
alone. If $e$ is rejected, the graphs remain unchanged. If $e$ is
accepted, we update each proper extension in which $e$ is outside
its requested bin by exchanging elements along a shortest path. We then pin $e$ in every matroid
and rebuild the graphs.

Building $D$ takes at most one oracle call for each pair
$(u,t)\in U\times[m]$ and one for each ordered pair of elements,
since each element belongs to at most one bin. This gives at most $2n^2$ calls
per graph. For each $M_i$, we build at most $n$ graphs to find the first proper
extension, one at the start of coloring and one after each of at most
$n$ acceptances. Thus we use $O(n^3)$ oracle calls per matroid and
$O(dn^3)$ in total. Each graph has $O(n^2)$ arcs, and the number
of searches is polynomial by \Cref{s:partition}.
\end{proof}

\section{Concluding remarks}\label{s:remarks}

\paragraph{The bound is best possible for some matroids.} Let $d\ge3$ be odd. The edges of the complete graph on $d+1$ vertices
can be partitioned into $d$ perfect matchings. Let $E$ be the set of vertices, and let $M_i$ be the partition matroid whose blocks are the
edges of the $i$th matching. Then $\chi(M_i)=2$ for every $i$. Any two elements of $E$ are in a common block of some $M_i$, so $d+1$ colors
are needed, and this is equal to $1+\sum_i(\chi(M_i)-1)$. Examples with larger $\chi(M_i)$ come from projective
planes. If there is a projective plane with $d$ points on each line, then there are $d$ partition matroids with $\chi(M_i)=d-1$ that need
$(d-1)^2=1+d(d-2)$ colors~\cite{ABGK,ABJKZ}. For $d=2$, take the graphic matroid of $K_4$ and the partition
matroid whose blocks are the three perfect matchings of $K_4$. Both have $\chi=2$. A
common independent set with three edges is a spanning tree with one edge from each perfect matching. It must consist of the three edges at a vertex,
and then the other three edges form a triangle. So two colors are not enough, and $3=1+1+1$ colors are needed.

\paragraph{Additional conflicts.} Suppose we are also given a graph $H$ on $E$, and no color class may contain two
adjacent elements. We change the algorithm so that $e$ is also rejected if it is adjacent to an element that is already in $S_j$. Each
neighbor of $e$ is colored only once, so this causes at most $\deg_H(e)$ further rejections. Hence every $e$ is colored by the time it has been offered
$1+\deg_H(e)+\sum_i(k_i-1)$ colors, and a list with this many colors is enough for $e$.

\paragraph{A bound for each element.} When the edges of a bipartite graph are colored greedily, an edge $uv$ is colored after at most
$\deg(u)+\deg(v)-1$ offers, which can be much smaller than the bound in \Cref{t:main}. One can consider a refined bound for general matroids as well. For
each $i$, let $\emptyset=F_0\subset F_1\subset\dots\subset F_m=E$ be flats of $M_i$. For each $t$, let $N_t$ be the matroid on $F_t\sm F_{t-1}$ in
which $A$ is independent if $r_i(F_{t-1}\cup A)=r_i(F_{t-1})+|A|$, where $r_i$ is the rank function of $M_i$. It has no loops, since $F_{t-1}$ is a flat. If
$I\cap(F_t\sm F_{t-1})$ is independent in $N_t$ for every $t$, then $r_i(I\cap F_t)=|I\cap F_t|$ for every $t$ by induction, so $I$ is
independent in $M_i$. We can therefore run the algorithm with separate bins for each $N_t$, using $\chi(N_t)$ bins. Let
$k_i(e)=\chi(N_t)$ for $e\in F_t\sm F_{t-1}$. The proof of \Cref{t:main} shows that $e$ is colored by the time it has been
offered $1+\sum_i(k_i(e)-1)$ colors. For bipartite graphs, we can order the non-isolated vertices on each side and let $F_t$ be the set of
edges at the first $t$ of them. Then $k_i(e)$ is the degree of an endpoint of $e$, and we get the bound $\deg(u)+\deg(v)-1$.
For list coloring, this means that the lists can have different sizes. A list of $1+\sum_i(k_i(e)-1)$ colors is enough for $e$.

The flats can be chosen so that $k_i(e)\le\chi(M_i)$ for all $e$. Given $F_{t-1}\neq E$, let $F_t$ be a flat that maximizes the
ratio $(|F|-|F_{t-1}|)/(r_i(F)-r_i(F_{t-1}))$ over all flats $F$ that properly contain $F_{t-1}$, and let $\rho_t$ be the maximum. By the matroid
union theorem, $\chi(N_t)=\lceil\rho_t\rceil$. The flat $F_{t+1}$ was a candidate when $F_t$ was chosen, so $|F_{t+1}|-|F_{t-1}|\le\rho_t(r_i(F_{t+1})-r_i(F_{t-1}))$. Subtracting $|F_t|-|F_{t-1}|=\rho_t(r_i(F_t)-r_i(F_{t-1}))$ gives $\rho_{t+1}\le\rho_t$. Finally,
$\rho_1\le\chi(M_i)$, because $F_1$ can be covered by $\chi(M_i)$ independent sets, each with at most $r_i(F_1)$ elements.

\subsection*{AI Disclosure}
We used GPT~6.3 Astra to develop proof strategies. We obtained the results concurrently with and independently of the recent work~\cite{ABJKZ}. We used Claude Opus 5.6 and GPT~6.3 Astra to simplify the arguments and prepare the draft. The authors have verified the results in the paper and take full responsibility for the content.

\bibliography{references}

\end{document}